\documentclass[%
reprint,
amsmath,amssymb,
aps,
pra,
onecolumn,
superscriptaddress
]{revtex4-2}

\usepackage[english]{babel}
\usepackage{graphicx}%
\usepackage{svg}
\usepackage{bbm}%
\usepackage{hyperref}%
\usepackage{cleveref}
\usepackage{xcolor}
\usepackage{physics}
\usepackage{relsize}
\usepackage{amsthm}
\usepackage{csquotes}
\usepackage{todonotes}
\usepackage{bbold}

\usepackage{ragged2e}

\newcommand{\mB}{\mathcal{B}}
\newcommand{\mE}{\mathcal{E}}

\newcommand{\mO}{\mathcal{O}}
\newcommand{\mP}{\mathcal{P}}

\newcommand{\mS}{\mathcal{S}}

\newcommand{\1}{\mathbb{1}}

\usepackage{mathtools}

\makeatletter
\newcommand*{\rom}[1]{\expandafter\@slowromancap\romannumeral #1@}
\makeatother

\usepackage{xr}
\definecolor{revisioncyan}{RGB}{0,145,170}

\crefname{claim}{Claim}{Claims}
\crefname{cor}{Corollary}{Corollaries}

\hypersetup{
  colorlinks=true,
  linkcolor=blue!55!black,
  citecolor=blue!55!black,
  urlcolor=blue!55!black
}

\begin{document}

\title{Broadcasting Quantum Information with Dicke Entanglement}

\newcommand{\affECNU}{State Key Laboratory of Precision Spectroscopy, East China Normal University, Shanghai 200241, China}
\newcommand{\affNTU}{Nanyang Quantum Hub, School of Physical and Mathematical Sciences, Nanyang Technological University, Singapore 637371, Republic of Singapore}
\newcommand{\affCQT}{Centre for Quantum Technologies, Nanyang Technological University, Singapore 637371, Republic of Singapore}
\newcommand{\affIAIC}{Institute of Advanced Intelligence and Computing (IAIC), Agency for Science, Technology and Research (A*STAR), 1 Fusionopolis Way, \#16-16 Connexis, Singapore 138632, Republic of Singapore}
\newcommand{\affHNL}{Shanghai Branch, Hefei National Laboratory, Shanghai 201315, China}
\newcommand{\affCQ}{Chongqing Key Laboratory of Precision Optics, Chongqing Institute of East China Normal University, Chongqing 401121, China}
\newcommand{\affSXU}{Collaborative Innovation Center of Extreme Optics, Shanxi University, Taiyuan, Shanxi 030006, China}

\author{Bowen Wang}
\thanks{These authors contributed equally to this work.}
\affiliation{\affECNU}

\author{Xiangjing Liu}
\thanks{These authors contributed equally to this work.}
\affiliation{\affNTU}
\affiliation{\affCQT}

\author{Jiacheng Sun}
\affiliation{\affECNU}

\author{Hongyu Yang}
\affiliation{\affECNU}

\author{Wanping Zhou}
\affiliation{\affECNU}

\author{Yunlong Xiao}
\email{mathxiao123@gmail.com}
\affiliation{\affIAIC}

\author{Dian Wu}
\email{dwu@lps.ecnu.edu.cn}
\affiliation{\affECNU}
\affiliation{\affHNL}

\author{Jian Wu}
\email{jwu@phy.ecnu.edu.cn}
\affiliation{\affECNU}
\affiliation{\affSXU}
\affiliation{\affCQ}

\begin{abstract}
Quantum information, unlike its classical counterpart, cannot be broadcast. 
Virtual broadcasting offers a way around this fundamental restriction by combining quantum operations with classical post-processing. 
Its practical value, however, depends on whether it requires fewer input copies than direct distribution to the receivers.
Here we show how multipartite Dicke entanglement brings sample-efficient virtual broadcasting within experimental reach.
The resulting protocol, which we call Dicke broadcasting, maintains a bounded sample overhead irrespective of network size and identifies seven receivers as the threshold beyond which Dicke broadcasting becomes more sample-efficient than direct distribution.
We experimentally realize this protocol using an eight-photon Dicke state, demonstrating ultrahigh-fidelity virtual broadcasting from one sender to seven receivers.
Our work marks the first realization of practical broadcasting, laying the foundation for scalable quantum networking and distributed quantum information processing.
\end{abstract}

\maketitle

Classical broadcasting enables multiple users to access the same information without requiring a separate transmission to each user~\cite{1054727}. 
From wireless communication~\cite{Tse_Viswanath_2005} to distributed computing~\cite{peleg2000distributed}, this capability is central to the efficiency and scalability of modern information technologies~\cite{cover1991elements}.
Extending broadcasting to the quantum states, however, encounters a fundamental obstacle. 
The no-cloning theorem precludes any quantum channel from producing independent, perfect copies of an arbitrary unknown quantum state~\cite{Wootters1982,Dieks1982,LamasLinares2002,Scarani2005,Lou2024}.
Quantum broadcasting relaxes this notion by allowing correlations among the outputs, requiring only that each marginal reproduce the input state. 
Yet even this weaker condition cannot be satisfied universally, as established by the no-broadcasting theorem~\cite{Barnum1996}.
Can quantum networks reap the benefits of broadcasting without physically replicating quantum states?

The answer lies in the distinction between possessing a quantum state and accessing the information it encodes.
For many quantum information processing tasks, it suffices to estimate certain properties of the state~\cite{Biamonte2017,RevModPhys.92.015003,Cerezo2021}. 
Virtual broadcasting~\cite{Parzygnat2024,Yao2024,Zheng2025} exploits this distinction by combining quantum channels with classical post-processing, allowing each receiver to estimate the expectation values of their chosen observables~\cite{PhysRevX.9.031013,PhysRevLett.132.050203,PhysRevLett.133.030801,PhysRevLett.133.120804}. 
Such post-processing can amplify statistical fluctuations, requiring more copies of the input state to achieve a given precision.
Recovering the functionality of broadcasting therefore does not, by itself, confer an advantage in sample complexity~\cite{Xiao2025NoPractical}.
Under conventional symmetry requirements, the sample cost of virtual broadcasting exceeds that of direct distribution, undermining the very efficiency that makes broadcasting valuable~\cite{Xiao2025Framework}.
Relaxing these requirements makes virtual broadcasting practical in sufficiently large networks, where its sample cost falls below that of direct distribution~\cite{Wang2026Practical}.
The outstanding challenge is then to make practical broadcasting a reality in quantum networks~\cite{Kimble2008,Ren2017,Liao2017,Chen2021,RevModPhys.94.035001,Liu2024,doi:10.1126/sciadv.adp6442}.

We address this challenge by introducing Dicke broadcasting, a protocol that exploits multipartite Dicke entanglement~\cite{Dicke1954,Wieczorek2009,Chen2023,PhysRevLett.98.063604,PhysRevLett.107.080504,PhysRevLett.112.155304,Zou2018,PhysRevLett.113.040503} to make virtual broadcasting sample-efficient in quantum networks (Fig.~\ref{fig:Virtual_quantum_broadcasting}a).
By explicitly constructing the constituent channels and their combination weights, we derive the sample cost of Dicke broadcasting and identify seven receivers as the threshold for outperforming direct distribution (Fig.~\ref{fig:Virtual_quantum_broadcasting}b). 
This threshold reveals a fundamental difference in how physical and virtual broadcasting scale. 
Whereas the impossibility of physical broadcasting to two receivers extends to arbitrarily large networks, virtual broadcasting can become sample-efficient as the network grows.  
Guided by this insight, we implement Dicke broadcasting in an eight-photon quantum network, with Dicke entanglement shared between one sender and seven receivers. 
Across a tomographically complete set of inputs, we achieve an average reconstruction fidelity of $0.991\pm0.005$, marking the first experimental realization of virtual broadcasting with a provable sample-efficiency advantage over direct distribution. 
Our results add broadcasting to the repertoire of quantum network capabilities~\cite{wang2026lossresilientquantumnetworkingdicke,sun2026experimentalcertificationmultipartitebell}, unlocking new possibilities for large-scale quantum information processing.


\section*{RESULTS}


\subsection*{Virtual Broadcasting via Dicke Entanglement}

How can a single sender share quantum information with multiple receivers across a network?
Requiring each receiver's marginal to match the input amounts to quantum broadcasting.
For Alice to send an unknown state $\rho$ to Bob and Claire in this way, a quantum channel $\mB_{A\to BC}$ must satisfy $\Tr_{B}[\mB(\rho)]=\Tr_{C}[\mB(\rho)]=\rho$ for every $\rho$, which the no-broadcasting theorem rules out~\cite{Barnum1996}.
Yet many tasks in quantum computing and quantum machine learning require only expectation values $\Tr[\rho\,\mO]$, rather than access to the physical state~\cite{Biamonte2017,RevModPhys.92.015003,Cerezo2021}.
Virtual broadcasting meets this need through quantum information processing and classical post-processing~\cite{Parzygnat2024,Yao2024,Zheng2025}.
It uses two quantum channels, $\mB_{+}$ and $\mB_{-}$, with positive weights $a$ and $b$, chosen so that $a\mB_{+}-b\mB_{-}$ is Hermitian- and trace-preserving with identity marginals.
Bob then reconstructs the expectation value as $a\Tr[\mB_{+}(\rho)\cdot\mO\otimes\1]-b\Tr[\mB_{-}(\rho)\cdot\mO\otimes\1]=\Tr[\rho\,\mO]$, with an analogous relation for Claire. 
The required statistics are thus recovered without physically broadcasting the state~\cite{Xiao2025NoPractical,Xiao2025Framework,Wang2026Practical}.

\begin{figure}[t]
    \centering
    \includegraphics[width=\linewidth]{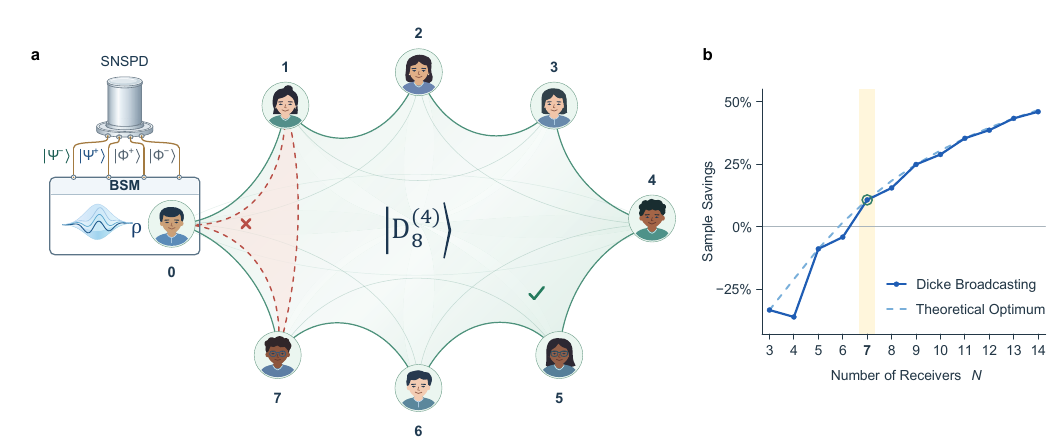}
    \caption{
    \textbf{Dicke Broadcasting.}
    a. The Dicke broadcasting protocol requires more samples than direct distribution for two receivers (red) and fewer for seven (green), making virtual broadcasting practical in the larger network. 
    The sender at node 0 performs a Bell-state measurement (BSM) on the input $\rho$ and its share of the balanced Dicke state $\lvert D_8^{(4)}\rangle$ (Eq.~\eqref{Eq:Dicke}).
    b. We plot the percentage of samples saved by 1-to-N Dicke broadcasting relative to direct distribution, $1-C_{\mathrm{Dicke}}(N)/N$, where $C_{\mathrm{Dicke}}(N)$ is the sample cost of Dicke broadcasting given in Eq.~\eqref{eq:Cost_Dicke}.
    The Dicke broadcasting (solid) matches the theoretical optimum (dashed) for every odd $N$. 
    Its first sample complexity advantage occurs at $N=7$ (shaded), with a $10.7\%$ reduction in samples.
    }
    \label{fig:Virtual_quantum_broadcasting}
\end{figure}

Turning this reconstruction into a practical protocol requires an explicit channel construction and an assessment of its sample overhead. 
We use Dicke entanglement to realize the channels $\mB_{\pm}$ and determine the corresponding weights, yielding a protocol we call Dicke broadcasting (Fig.~\ref{fig:Virtual_quantum_broadcasting}).
For one sender and $N$ receivers, the $(N+1)$-qubit Dicke state is the normalized equal superposition of all computational basis states with $k$ excitations~\cite{Dicke1954}:
\begin{equation}
\ket{D_{N+1}^{(k)}}
\coloneqq\binom{N+1}{k}^{-1/2}
\sum_i \mP_i
\left(
\ket{0}^{\otimes(N+1-k)}
\otimes
\ket{1}^{\otimes k}
\right),
\label{Eq:Dicke}
\end{equation}
where $\mP_i$ runs over all distinct permutations.
This symmetry places all receivers on equal footing, making Dicke states a natural resource for quantum networking~\cite{Prevedel2009,Chiuri2012,wang2026lossresilientquantumnetworkingdicke,sun2026experimentalcertificationmultipartitebell}.

\begin{figure}[t]
    \centering
    \includegraphics[width=0.6\linewidth]{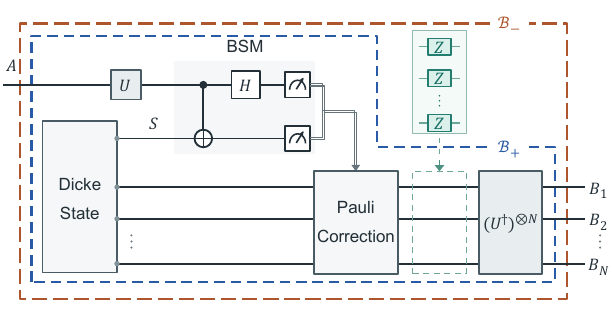}
    \caption{
    \textbf{Quantum Circuit for Dicke Broadcasting.}
    BSM on the input $A$ and Alice's resource qubit $S$ determines the Pauli correction at each receiver $B_i$ with $i\in\{1,\ldots, N\}$.
    Averaging over $U\in\mS$ gives $\mB_{+}$. 
    Inserting a phase flip $Z$ between the correction and the random unitary yields $\mB_{-}$.
    Combining the two channels as $7\mB_{+}/4-3\mB_{-}/4$ realizes Dicke broadcasting.
    }
    \label{fig:dicke_broadcast_circuit}
\end{figure}

Our Dicke broadcasting begins with a Bell-state measurement (BSM) on Alice's input and her share of the Dicke state (Fig.~\ref{fig:dicke_broadcast_circuit}). 
She measures in the basis $\ket{\Phi^\pm}\coloneqq(\ket{00}\pm\ket{11})/\sqrt{2}$, $\ket{\Psi^\pm}\coloneqq(\ket{01}\pm\ket{10})/\sqrt{2}$, and communicates the outcome to all receivers. 
For $\Phi^+$, $\Phi^-$, $\Psi^+$ and $\Psi^-$, each receiver applies $X$, $ZX$, $\1$ and $Z$, respectively. Together, the BSM and conditional corrections realize $\mE_{+}$; an additional phase flip $Z$ on every receiver's qubit gives $\mE_{-}$. All Bell outcomes are retained, so both channels are deterministic. We obtain $\mB_{\pm}$ by twirling these channels over the ensemble $\mS\coloneqq\{\1, H, HS^{\dagger}\}$, where $H$ is the Hadamard gate and $S=\operatorname{diag}(1,i)$ is the phase gate. For each $U\in\mS$, Alice applies $U$ to the input before the BSM, and each receiver applies $U^{\dagger}$ to their output after the Pauli correction. Averaging over $\mS$ yields
\begin{align}\label{eq:B_pm}
    \mB_{\pm}(\rho)\coloneqq\frac{1}{3}\sum_{U\in\mS}
    (U^{\dagger})^{\otimes N}
    \mE_{\pm}(U\rho \,U^{\dagger})
    (U)^{\otimes N}.
\end{align}
We choose the balanced Dicke state $\lvert D_{N+1}^{((N+1)/2)}\rangle$ for odd $N$ and the equal mixture $\sum_{k=N/2}^{N/2+1}\lvert D_{N+1}^{(k)}\rangle\langle D_{N+1}^{(k)}\rvert/2$ for even $N$.
In both cases, the coefficients $a=2-1/c(N)$ and $b=1-1/c(N)$, where $c(N)\coloneqq\lceil(N+1)/2\rceil$, ensure that $a\mB_{+}-b\mB_{-}$ has identity marginals for every input, completing the protocol.

The practical value of virtual broadcasting depends on whether it uses fewer copies than direct distribution~\cite{Xiao2025NoPractical,Xiao2025Framework,Wang2026Practical}, whereby each receiver is supplied with sufficient copies to achieve a target estimation precision.
Let $n_Q$ denote the number of copies each receiver needs to estimate an observable to this precision.
In units of $n_Q$, direct distribution to $N$ receivers costs $C_{\mathrm{dir}}(N)=N$.
Dicke broadcasting samples $\mB_{\pm}$ with probabilities proportional to $a$ and $b$, incurring a sample overhead of
\begin{align}\label{eq:Cost_Dicke}
    C_{\mathrm{Dicke}}(N)
    =
    (a+b)^2
    =
    \left(3-\frac{2}{c(N)}\right)^2.
\end{align}
The protocol is therefore practical when $C_{\mathrm{Dicke}}(N)<C_{\mathrm{dir}}(N)$.
This condition holds precisely when $N>6.25$, setting the threshold for
practical Dicke broadcasting at seven receivers.
As detailed in the Supplementary Information (SI), the balanced construction minimizes the sampling overhead within the Dicke state family considered here and requires fewer samples than its GHZ counterpart~\cite{Greenberger1989}.
Beyond its established roles in open-destination teleportation and telecloning~\cite{wang2026lossresilientquantumnetworkingdicke}, Dicke entanglement now enables practical broadcasting, a key capability for powering quantum networks and sharing quantum information.


\subsection*{Experimental Demonstration of Dicke Broadcasting}

\begin{figure}[t]
    \centering
    \includegraphics[width=\linewidth]{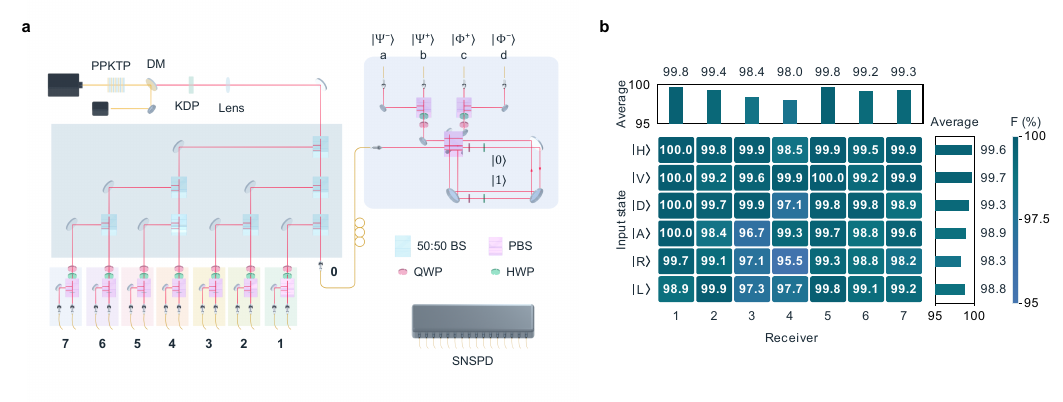}
    \caption{
    \textbf{Experimental Demonstration of Dicke Broadcasting.}
    a. Photonic implementation of Dicke broadcasting from one sender (mode 0) to seven receivers (modes 1-7). 
    Four photon pairs generated by type-II spontaneous parametric down-conversion in a PPKTP crystal are distributed across eight spatial modes by cascaded 50:50 beam splitters (BSs), preparing $\lvert D_8^{(4)}\rangle$ upon eightfold coincidence postselection. 
    At the sender, a Sagnac interferometer enables path-polarization encoding and Bell-state discrimination at ports a-d.
    The receivers perform local polarization measurements using quarter-wave plates (QWPs), half-wave plates (HWPs) and polarizing beam splitters (PBSs). 
    Photons are detected by superconducting nanowire single-photon detectors (SNSPDs). 
    DM and KDP denote the dichroic mirror and potassium dihydrogen phosphate crystal, respectively.
    b. Reconstruction fidelities for $\ket{H}$, $\ket{V}$, $\ket{D}$, $\ket{A}$, $\ket{R}$, and $\ket{L}$ across seven receivers. 
    Each matrix element quantifies the fidelity between the reconstructed and corresponding input states. 
    The upper and right bar charts show fidelities averaged over input states and receivers, respectively, yielding an overall mean of $99.1\pm0.5\%$.
    Statistical uncertainties are estimated from 10,000 bootstrap replicates.
    }
    \label{fig:experimental_setup}
\end{figure}

An eight-photon quantum network enables the first experimental realization of practical broadcasting through a protocol with a provable sample-efficiency advantage over direct distribution.
To access this advantage, we distribute balanced Dicke entanglement between one sender and seven receivers, reaching the threshold at which Dicke broadcasting becomes practical.
Four photon pairs are generated by type-II spontaneous parametric down-conversion in a PPKTP crystal pumped by a pulsed laser, with the experimental setup shown in Fig.~\ref{fig:experimental_setup}a.
A cascaded network of 50:50 beam splitters distributes the photons across eight spatial modes. 
Postselection on eightfold coincidences with one detection per mode ideally prepares $\lvert D_8^{(4)}\rangle$ (Eq.~\eqref{Eq:Dicke}), with an average coincidence rate of approximately $0.033\,\mathrm{Hz}$.
We determine the state fidelity from 29 collective polarization measurement settings using an exact decomposition of the Dicke-state projector~\cite{Toth2009,wang2026lossresilientquantumnetworkingdicke}.
The measured fidelity of $0.912\pm0.011$ exceeds the biseparable threshold of $4/7$, certifying genuine eight-partite entanglement.

The polarization of the photon in mode 0 encodes the input state $\psi$, whose observable expectation values are to be estimated by each receiver. 
Its path degree of freedom carries the sender's share of the Dicke state, while the photons in modes 1-7 are distributed among the seven receivers, one per receiver (Fig.~\ref{fig:experimental_setup}a).
In the sender's Sagnac interferometer, the central polarizing beam splitter transmits $\ket{H}$ into path $\ket{0}$ and reflects $\ket{V}$ into path $\ket{1}$, producing $(\ket{H}\ket{0}\lvert D_7^{(4)}\rangle+\ket{V}\ket{1}\lvert D_7^{(3)}\rangle)/\sqrt{2}$.
Wave plates prepare the same polarization $\psi$ in both counterpropagating paths, yielding $\ket{\psi}\otimes(\ket{0}\lvert D_7^{(4)}\rangle+\ket{1}\lvert D_7^{(3)}\rangle)/\sqrt{2}$.
Selecting $\ket{\Psi^+}$ at port b and $\ket{\Psi^-}$ at port a realizes $\mE_+$ and $\mE_-$, respectively, without active feed-forward.
For each $U\in\mS$, the sender prepares $U\ket{\psi}$ and each receiver measures $U\mO U^\dagger$.
Averaging over $\mS$ gives the local means for the twirled channels $\mB_{\pm}$ (Eq.~\eqref{eq:B_pm}).

Each receiver estimates $\bra{\psi}\mO\ket{\psi}$ from the weighted difference of the two local means.
The Dicke broadcasting fixes the coefficients of the virtual map $a\mB_{+}-b\mB_{-}$ at $a=7/4$ and $b=3/4$ for every input state, as detailed in SI.
To test broadcasting of arbitrary qubit states, we prepare the six polarization eigenstates of the three Pauli bases, $\ket{H}$, $\ket{V}$, $\ket{D/A}=(\ket{H}\pm\ket{V})/\sqrt{2}$, and $\ket{R/L}=(\ket{H}\pm i\ket{V})/\sqrt{2}$, which form a tomographically complete set.
For each input $\ket{\psi}$, we reconstruct a density matrix
$\widehat{\rho}_{\psi,j}$ from receiver $j$'s local measurement records
for both channels. 
We quantify its agreement with the prepared state by
the fidelity $F_{\psi,j}=\bra{\psi}\widehat{\rho}_{\psi,j}\ket{\psi}$.
Figure~\ref{fig:experimental_setup}b shows the reconstruction fidelity at
each receiver averaged over the six inputs. 
Across the seven receivers,
these values range from $0.980\pm0.013$ to $0.998\pm0.006$, with an
overall mean of $0.991\pm0.005$.
Theoretically, the channels $\mB_+$ and $\mB_-$ scale the expectation values of Pauli observables by $3/7$ and $-1/3$, respectively.
Experimentally, we characterize these scaling by measuring all three Pauli observables for each of the six input states at all seven receivers. 
The resulting mean values of $0.426$ and $-0.340$ agree closely with theory. 
Further experimental data and detailed analysis are provided in SI.
At this network size, the fixed weights of the Dicke broadcasting protocol give a sample overhead of $6.25$, below the direct-distribution benchmark of $7$. 
The experiment thus realizes practical broadcasting for the first time, with ultrahigh-fidelity
recovery at all receivers.


\section*{Discussions}

Multipartite entanglement can fundamentally reshape how the sample cost of virtual broadcasting scales with network size. 
With Dicke broadcasting, information sharing becomes increasingly sample-efficient relative to direct distribution as the number of receivers grows. 
Central to this advantage is the structure of the shared entanglement. 
As shown in SI, Dicke entanglement incurs a lower sample overhead than GHZ entanglement, with balanced Dicke states minimizing this overhead for any odd number of receivers. 
As the network grows, the sample overhead of Dicke broadcasting approaches nine, whereas the sample cost of direct distribution grows linearly with the number of receivers.
By implementing Dicke broadcasting in an eight-photon quantum network, we experimentally demonstrate for the first time a virtual broadcasting protocol with a provable sample-efficiency advantage over direct distribution.
These results expand the operational capabilities of quantum networks, opening a route towards scalable and sample-efficient quantum information distribution. 

Beyond networking, the connection between virtual broadcasting and quantum states over time provides a natural framework for simulating temporal quantum correlations~\cite{Parzygnat2024}. 
Can virtual broadcasting also circumvent the measurement-disturbance trade-off associated with Heisenberg's uncertainty principle~\cite{Heisenberg1927,PhysRevA.67.042105,Erhart2012,PhysRevLett.111.160405,tv7g-jcnk} by allowing incompatible observables to be probed separately rather than sequentially? 
Moreover, the impossibility of protecting quantum information through simple replication underlies the need for quantum error correction~\cite{PhysRevA.52.R2493,RevModPhys.87.307,Campbell2017}. 
Could virtual broadcasting offer new strategies for combating noise in fault-tolerant quantum computing?
On the experimental front, extending the preparation of Dicke states beyond eight photons would enable us to implement virtual broadcasting in larger quantum networks. Pursuing these directions could deepen our understanding of quantum theory and extend the reach of quantum technologies.

\section*{Methods}

\subsection*{Photonic Resource Preparation and Detection}

A collinear type-II spontaneous parametric down-conversion (SPDC) source generates the photon pairs required for eight-photon Dicke-state preparation.
A mode-locked Ti:sapphire laser pumps a periodically poled KTiOPO$_4$ (PPKTP) crystal with $140\,\mathrm{fs}$ pulses at $775\,\mathrm{nm}$ and a repetition rate of $80\,\mathrm{MHz}$, producing orthogonally polarized photon pairs near $1550\,\mathrm{nm}$ with a single-pair generation probability of approximately $0.039$ per pulse.
KDP crystals compensate for the temporal walk-off between the two polarizations.
A cascaded network of non-polarizing 50:50 beam splitters then distributes the photons among eight spatial modes (Fig.~\ref{fig:experimental_setup}a).

Photons are detected using superconducting nanowire single-photon detectors (SNSPDs), with a mean collection-and-detection efficiency of $0.726$ across the eight spatial modes.
Postselection on eightfold coincidences with one detection in each spatial mode ideally prepares $\lvert D_8^{(4)}\rangle$ from the four-pair emission component.
As the detectors do not resolve photon number, higher-order emissions can also contribute to the accepted coincidences, whose impact is analyzed in the Supplementary Information.
The resource-state fidelity is determined from 29 collective polarization measurement settings obtained from an exact decomposition of the Dicke-state projector~\cite{Toth2009,wang2026lossresilientquantumnetworkingdicke}.
Each setting is measured for $6\,\mathrm{h}$, yielding approximately 720 eightfold coincidences at a mean coincidence rate of $0.033\,\mathrm{Hz}$.
The total acquisition time for resource-state characterization is $174\,\mathrm{h}$.

\subsection*{Polarization-Path Bell-State Analysis}

At the sender (mode~0), a Sagnac interferometer based on a polarizing beam splitter (PBS) coherently maps the sender's Dicke-state polarization onto the spatial paths $\ket{0}_{\mathrm{path}}$ and $\ket{1}_{\mathrm{path}}$.
Wave plates in the two paths independently rotate $\ket{H}$ and $\ket{V}$ into the same input polarization $\ket{\psi}_{\mathrm{pol}}$, while preserving the entanglement between the path qubit and the remaining seven photons.
The two qubits encoded in the sender's photon are measured in the Bell basis
\begin{equation}
\begin{aligned}
\ket{\Psi^\pm}
&=\frac{
\ket{H}_{\mathrm{pol}}\ket{1}_{\mathrm{path}}
\pm\ket{V}_{\mathrm{pol}}\ket{0}_{\mathrm{path}}
}{\sqrt{2}},\\
\ket{\Phi^\pm}
&=\frac{
\ket{H}_{\mathrm{pol}}\ket{0}_{\mathrm{path}}
\pm\ket{V}_{\mathrm{pol}}\ket{1}_{\mathrm{path}}
}{\sqrt{2}},
\end{aligned}
\label{eq:methods_polarization_path_bell_basis}
\end{equation}
where the subscripts $\mathrm{pol}$ and $\mathrm{path}$ denote the polarization and path degrees of freedom, respectively.

Recombination at the central PBS separates the $\ket{\Phi^\pm}$ and $\ket{\Psi^\pm}$ families into distinct output paths.
Within each output path, the relative signs of the Bell states are encoded in the orthogonal polarizations $\ket{D}$ and $\ket{A}$.
Half-wave plates oriented at $22.5^\circ$ rotate these polarizations into $\ket{H}$ and $\ket{V}$ for subsequent PBS analysis.
The four detection ports $a$, $b$, $c$ and $d$ correspond to $\ket{\Psi^-}$, $\ket{\Psi^+}$, $\ket{\Phi^+}$ and $\ket{\Phi^-}$, respectively.
For the ideal Dicke resource, selecting ports~$b$ and~$a$ realizes the channels $\mE_+$ and $\mE_-$ without active feed-forward.

\subsection*{Channel Twirling and Input Recovery}

The unitary transformations required for channel twirling are incorporated into the input preparation and receiver polarization measurements.
For each $U\in\mS=\{\1,H,HS^\dagger\}$, the sender prepares $U\ket{\psi}$ and each receiver measures $U\mO U^\dagger$, where $\mO\in\{X,Y,Z\}$.
Data are acquired for equal durations per setting and normalized separately for each selected Bell outcome and unitary setting.
Equal-weight averaging over the three unitary settings yields the Pauli expectation vectors $\widetilde{\boldsymbol e}_{\pm,j}$, containing the expectation values of $X$, $Y$ and $Z$ for channel $\mB_\pm$ at receiver~$j$.

Input expectation values are estimated by combining the corresponding local expectation values of $\mB_+$ and $\mB_-$ with the fixed weights $7/4$ and $-3/4$, respectively.
To reconstruct the input state, we instead use all six Pauli expectation values measured through the two channels.
For an input Bloch vector $\boldsymbol r$, the ideal channels predict the local Bloch vectors $3\boldsymbol r/7$ and $-\boldsymbol r/3$.
These fixed theoretical relations connect the six measured expectation values to the three components of the input Bloch vector, without requiring any adjustment of the channel parameters to the experimental data.

\subsection*{Statistical Reconstruction and Uncertainty Analysis}

For each input $\ket{\psi}$ and receiver~$j$, we estimate the input Bloch vector by minimizing the difference between the measured and predicted expectation values, weighted by their statistical uncertainties and correlations:
\begin{equation}
\widehat{\boldsymbol r}
=
\underset{\|\boldsymbol r\|\leqslant1}
{\operatorname{arg\,min}}
\boldsymbol\Delta(\boldsymbol r)^{\mathsf T}
C^{-1}
\boldsymbol\Delta(\boldsymbol r),
\label{eq:joint_input_estimation}
\end{equation}
where
\begin{equation}
\boldsymbol\Delta(\boldsymbol r)
=
\begin{pmatrix}
\widetilde{\boldsymbol e}_{+,j}-\frac{3}{7}\boldsymbol r\\
\widetilde{\boldsymbol e}_{-,j}+\frac{1}{3}\boldsymbol r
\end{pmatrix}
\end{equation}
and $C$ is the $6\times6$ covariance matrix obtained by propagating the photon-counting uncertainties through the channel averaging procedure.
The constraint $\|\boldsymbol r\|\leqslant1$ ensures that the reconstructed state $\widehat{\rho}_{\psi,j}=(\1+\widehat{\boldsymbol r}\cdot\boldsymbol\sigma)/2$ is a valid density matrix.
Its fidelity with the prepared state is evaluated as $F_{\psi,j}=\bra{\psi}\widehat{\rho}_{\psi,j}\ket{\psi}$, with the prepared state used only as the reference for this comparison.

Statistical uncertainties are estimated using $10^4$ multinomial bootstrap replicates of the seven-receiver joint-outcome histograms.
For each recorded measurement setting and Bell branch, the counts of the $2^7=128$ possible joint outcomes are resampled according to their observed frequencies, with the total coincidence count fixed.
The same resampled histogram is used for all seven receivers to preserve correlations between their measurement outcomes.
Each replicate repeats the channel averaging, covariance estimation and reconstruction for all 42 input-receiver combinations.
Receiver-level fidelities are averaged equally over the six input states, and the network-wide fidelity is averaged over all 42 combinations within each replicate.
The reported uncertainties are the standard deviations of the resulting bootstrap distributions.
\section*{Data availability}

The data that support the findings of this study are available from the corresponding authors upon reasonable request.

\section*{Acknowledgements}

This work is supported by the Quantum Science and Technology-National Science and Technology Major Project (Grant No. 2025ZD0301000), the General Program of the National Natural Science Foundation of China (Grant No. 12474487), the Key Program of the Joint Funds of the National Natural Science Foundation of China (No. U26D8008), the National Natural Science Foundation of China (Grant No. 12521003), the Shanghai Pilot Program for Basic Research (No. TQ20240204), the Science and Technology Commission of Shanghai Municipality (No. 231c1402900), and the Shanghai Science and Technology Innovation Action Plan (Grant No. 24LZ1400200). 
X. L is funded by the National Quantum Office, hosted at A*STAR, under the RIE 2025 AQAS projects (S25Q9DA001 and S25Q9DA002), as well as the Centre for Quantum Technologies Funding Initiative (S24Q2d0009), the National Research Foundation of Singapore through the NRF Investigatorship Program (Award No. NRF-NRFI09-0010) and the Singapore Ministry of Education Tier 1 Grants (RT4/23 and RG91/25).
Y. X. is supported by A*STAR under its Career Development Fund (C243512002). 

\section*{Competing interests}

The authors declare no competing interests.

\section*{References}
\bibliography{references}

\end{document}